\documentclass[conference]{IEEEtran}
\IEEEoverridecommandlockouts

\usepackage{cite}
\usepackage{amsmath,amssymb,amsfonts}
\usepackage{algorithmic}
\usepackage{graphicx}
\usepackage{textcomp}
\usepackage{xcolor}
\usepackage{balance}
\usepackage{booktabs}   
\usepackage{microtype}
\usepackage{url}
\usepackage{subcaption}
\usepackage{multirow}
\usepackage{makecell}
\usepackage{enumitem}
\usepackage{tikz}
\usepackage{xparse}
\usetikzlibrary{shapes.geometric, arrows, positioning}
\usepackage[most]{tcolorbox}

\def\BibTeX{{\rm B\kern-.05em{\sc i\kern-.025em b}\kern-.08em
    T\kern-.1667em\lower.7ex\hbox{E}\kern-.125emX}}

\tcbset{textmarker/.style={enhanced, parbox=true, breakable, boxrule=0mm, boxsep=0.5mm, arc=0mm,
outer arc=0mm, left=1mm, right=0mm, top=0mm, bottom=0mm, toptitle=1mm,
bottomtitle=1mm, oversize, frame hidden}}
\newtcolorbox{promptBox}{textmarker, borderline west={1pt}{0pt}{black}, colback=black!5!white}
\newtcolorbox{takeawaysBox}{textmarker, borderline west={1pt}{0pt}{blue}, colback=black!0!white}
\newtcolorbox{limitationBox}{textmarker, borderline west={1pt}{0pt}{red}, colback=black!0!white}

\ExplSyntaxOn
\NewDocumentCommand{\takeaways}{m}
{
  \begin{takeawaysBox}
  \textbf{Takeaways.}
  \tl_if_in:nnTF {#1} {\item}
    {
      \begin{enumerate}[label=(\roman*), leftmargin=*, align=left]
      #1
      \end{enumerate}
    }
    {
      #1
    }
  \end{takeawaysBox}
}
\ExplSyntaxOff

\usepackage{hyperref}

\begin{document}

\title{Are DNSSEC Islands of Security a Practical Concern? Transport-Layer Fallbacks for Trust Recovery}

\author{\IEEEauthorblockN{Amogh R, Aditya Kulkarni, and Tamal Das}
\IEEEauthorblockA{\emph{Indian Institute of Technology Dharwad, India} \\
\{amogh.r, aditya.kulkarni, tamal\}@iitdh.ac.in}
}

\maketitle

\begin{abstract}
In DNSSEC, a broken chain-of-trust can create ``islands of security''. In such cases, nameservers can authenticate their own data but cannot establish trust with higher or lower levels in the DNS hierarchy, due to missing or invalid Delegation Signer (\texttt{DS}) records. This highlights the need for effective fallback mechanisms in DNSSEC-enabled query resolution. This paper first implements the DNS-over-TLS (DoT) fallback, which lets resolvers securely connect to authoritative nameservers and validate IP-bound certificates when valid \texttt{DS} records are missing. We then propose and implement a DNS-over-QUIC fallback that uses the QUIC transport protocol for faster, more efficient, and more secure transport. For both, we detail the signaling, handshake, and verification processes, then measure latency and network load across scenarios to compare their costs. Our implementation shows that the QUIC-based fallback significantly reduces resolution latency compared to the TLS-based fallback.
\end{abstract}


\section{Introduction}
\label{sec:Introduction}

The Domain Name System (DNS) translates human-readable domain names into IP addresses, forming a core component of the Internet's functionality. These mappings and other records are stored on nameservers, which respond to client queries for various record types such as \texttt{A} (IPv4), \texttt{AAAA} (IPv6), \texttt{MX} (Mail Records), \texttt{CNAME} (Canonical Name), and \texttt{NS} (Nameserver). Since a centralized database is impractical from the viewpoint of size, load, maintenance, failure recovery and attack surface, DNS uses a distributed -- in particular, hierarchical -- structure, where each nameserver manages a specific zone. Resolvers recursively follow \texttt{NS} records across zones to locate authoritative nameservers (ANS) and resolve queries.

DNS queries, which are transmitted over UDP or TCP without encryption~\cite{DNS_RFC}, lack confidentiality, integrity, and server authentication, leading to attacks such as cache poisoning and nameserver hijacking, as evidenced by the Kaminsky attack~\cite{kaminsky2008black} and SAD DNS~\cite{saddns}. To mitigate these threats, the Internet Engineering Task Force (IETF) introduced mechanisms such as source port randomization, bailiwick checking~\cite{bailiwick}, and \texttt{0x20} encoding~\cite{0x20_encoding}. While these techniques increase the difficulty of launching attacks, they do not guarantee the legitimacy of nameserver responses. As a result, integrity -- one of the fundamental requirements for secure data exchange -- remains unassured.

\begin{figure}[t]
    \centering
        \includegraphics[width=0.8\linewidth]{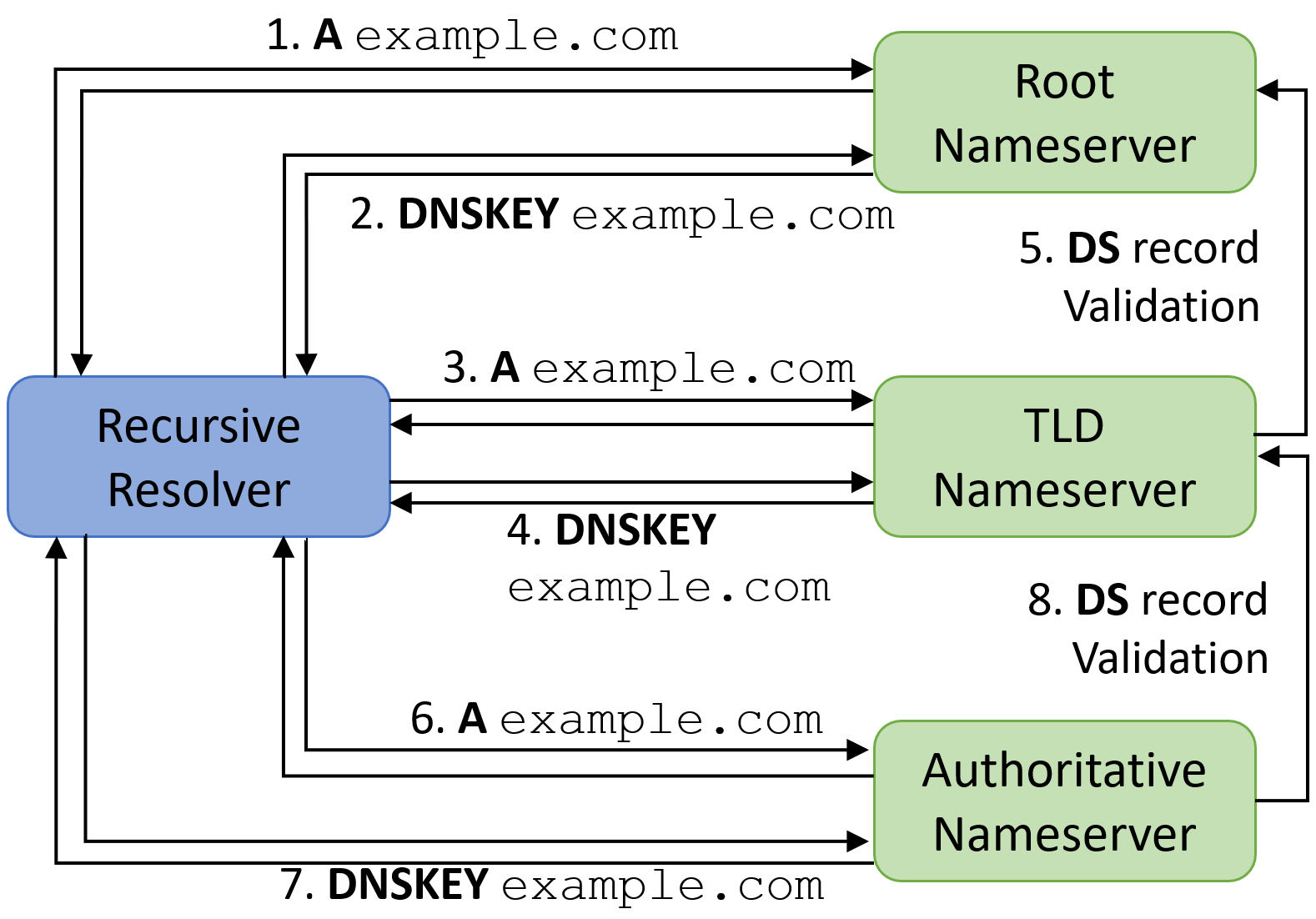}
    \caption{DNSSEC-enabled query resolution from recursive resolver to nameservers}
    \label{fig:dnssec-full-query}
\end{figure}
\textbf{Brief Overview of DNSSEC}: In the 2000s, Domain Name System Security Extensions (DNSSEC)~\cite{DNSSEC_RFC} was introduced to address security gaps related to message integrity and authenticity. DNSSEC uses digital signatures to ensure the authenticity of responses and can prevent integrity attacks, response injection, and various types of hijacking (except for nameserver hijacking). It introduces two key record types: Delegation Signer (\texttt{DS}) records, and \texttt{DNSKEY} records.

A DNSSEC-compliant nameserver groups related resource records (\texttt{A}, \texttt{AAAA}, \texttt{NS}, \texttt{CNAME}, etc.) into Resource Record Sets (\texttt{RRSets}). For each zone, an asymmetric Zone Signing Key (\texttt{ZSK}) pair is generated. Each \texttt{RRSet} is signed using the private \texttt{ZSK}, producing a Resource Record Signature (\texttt{RRSIG}).

A second asymmetric Key Signing Key (\texttt{KSK}) pair exists per nameserver. The public \texttt{ZSK} and the \texttt{KSK} together form the \texttt{DNSKEY RRSet}. The \texttt{DNSKEY RRSet} is signed using the private \texttt{KSK}. It should be noted that the \texttt{KSK} signs only the \texttt{DNSKEY RRSet}, while the \texttt{ZSK} signs all other \texttt{RRSet}s.

For a DNSSEC-enabled query (with the \texttt{DO} bit set), the resolver retrieves the corresponding answer \texttt{RRSet} and its \texttt{RRSIG}. To verify the \texttt{RRSIG} of the answer \texttt{RRSet}, the resolver requires the \texttt{DNSKEY} record. Hence, it queries the nameserver to obtain the \texttt{DNSKEY RRSet} and \texttt{DNSKEY RRSIG}. First, the public \texttt{KSK} is extracted and is used to verify the \texttt{DNSKEY RRSIG}. Upon successful verification, the public \texttt{ZSK} is extracted and used to validate the answer \texttt{RRSIG}.

In this setup, the \texttt{DNSKEY RRSet} is self-signed using the \texttt{KSK} of the same nameserver. Since DNS messages are transmitted in plaintext, an attacker can still spoof responses with forged signatures, leaving the system vulnerable to Man-in-the-Middle attacks. To address this, DNSSEC establishes a chain-of-trust between parent and child zones, allowing resolvers to validate signatures hierarchically.

To create a link in the chain-of-trust, the administrator of the child zone nameserver (say, an ANS) creates a digest of the \texttt{KSK} and provides it to the parent zone (here, a TLD) nameserver via the registrar. This digest, along with the metadata about the signing and hash algorithms, is published as a \texttt{DS} record at the parent nameserver. All \texttt{DS} records of a child zone are grouped into the \texttt{DS RRSet} and signed by the parent to produce an \texttt{RRSIG}.

During a DNSSEC-enabled query, when authority is delegated to the child nameserver, the parent also returns the corresponding \texttt{DS RRset} (in steps 1, 3 and 6 of Figure~\ref{fig:dnssec-full-query}). The resolver first verifies the \texttt{RRSIG} of the \texttt{DS RRSet} using the parent's \texttt{DNSKEY} (after steps 2, 4, and 7 in Figure~\ref{fig:dnssec-full-query}). Once verified, the \texttt{DS} records are used to validate the authenticity of the child's \texttt{DNSKEY} (in steps 5 and 8 of Figure~\ref{fig:dnssec-full-query}). Hence, the \texttt{DS} records enable resolvers to authenticate child zone keys, forming a verifiable trust path from the root nameservers to the ANSs and preventing attackers from spoofing signatures.

In the case of the root nameserver, where no higher-level entity exists, trust anchors (\texttt{DS} records) configured at the resolver are used to validate the root nameserver's \texttt{DNSKEY}.

\textbf{Shortfalls in DNSSEC Deployments}: DNSSEC deployment introduces challenges, including increased cryptographic computation and network overhead. Its slow adoption has left resolvers exposed to spoofing and cache poisoning, making comprehensive implementation critical for improving protocol security. In this paper, we examine the consequences of this slow deployment, specifically, the problem of ``Islands of Security''.

The problem of Islands of Security arises when at least one nameserver in the DNS trust chain does not implement DNSSEC, or when a parent nameserver fails to maintain up-to-date \texttt{DS} records for its child nameserver. This breaks the authentication chain, preventing validation of a domain's \texttt{DNSKEY} and rendering DNSSEC ineffective.

In practice, such a broken link often occurs near the end of the resolution chain. DNSSEC is widely deployed at root, generic Top-Level-Domain (\texttt{gTLD}), and country code Top-Level-Domain (\texttt{ccTLD}) nameservers. However, adoption remains low at the Second-Level Domains (\texttt{SLD}s/\texttt{2LD}s). According to~\cite{dnssec_deployment_maps}, as of November 2025, $\sim$93\% of the TLD records are signed at the root, whereas only about 7\% of the \texttt{2LD}s are signed. To address these gaps, we explore trust recovery mechanisms at the transport layer. Our key contributions are as follows.

\begin{enumerate}
    \item We propose and implement a QUIC-based transport-layer fallback mechanism for DNS resolution that is invoked when the DNSSEC chain-of-trust breaks.
    \item We implement a TLS-based fallback mechanism.
    \item We conduct a comparative experimental evaluation of TLS and QUIC fallbacks in terms of DNS query resolution latency under DNSSEC \texttt{DS} record validation failures, the code for which can be found in \cite{CodeBase}.
\end{enumerate}

The remainder of this paper is structured as follows: Section~\ref{sec:Related_Work} reviews DNS resolution protocols that provide confidentiality and integrity -- namely DNSCurve, DNS-over-TLS, and DNS-over-QUIC, and also a prior proposal to introduce a TLS-based fallback for integrity verification when the DNSSEC chain-of-trust breaks. Section~\ref{sec:Proposed_Work} presents our proposed approach, which uses a QUIC-based fallback mechanism to address DNSSEC chain-of-trust breaks. Section~\ref{sec:Experimental_Evaluation_DNSSEC} reports our experimental evaluation of these two transport-layer fallback mechanisms and compares them against standard DNSSEC across selected metrics. Finally, Section~\ref{sec:conclusion} concludes the paper and outlines directions for future work.

\section{Related Work}
\label{sec:Related_Work}
DNSSEC~\cite{DNSSEC_RFC} was introduced to provide origin authenticity and integrity for DNS data by enabling zone administrators to cryptographically sign their records, allowing resolvers to detect tampering and spoofed responses. It mitigates active attacks such as cache poisoning and Man‑in‑the‑Middle modifications by validating responses against a chain-of-trust rooted at public trust anchors.

However, DNSSEC does not provide confidentiality, as its goal is to ensure the correctness of mappings rather than conceal the contents of queries or responses; DNS records remain visible on the network. While DNSSEC prevents false answers, it does not address eavesdropping or metadata exposure. This separation of integrity and confidentiality motivated the development of encrypted DNS transport protocols.

As outlined in~\cite{dns_insecurity}, an early attempt to achieve both confidentiality and integrity was DNSCurve, proposed in 2009 but never standardized by the IETF. It aimed to replace DNSSEC and address its design limitations, such as zone enumeration vulnerabilities. However, the community has largely shifted towards encrypted transport protocols instead.

DNS-over-TLS (DoT)~\cite{DoT_RFC} standardizes the use of TLS to secure DNS communication, typically between stub and recursive resolvers, over TCP port 853. By using the TLS security model (certificate‑based authentication, negotiated ciphers, and replay protection), DoT provides confidentiality and integrity against passive eavesdropping and active on-path attacks. It can also be used between resolvers and ANSs. \\ \indent
\sloppy DNS-over-QUIC (DoQ)~\cite{DoQ_RFC} extends this approach by using QUIC~\cite{rfc9000}, a transport protocol that integrates TLS 1.3 with reliable, multiplexed streams over UDP. By combining transport and cryptographic handshakes, QUIC reduces connection setup latency and supports features such as 0-RTT resumption, improving performance over TCP-based approaches like DoT. \\ \indent
Combining the ideas of DNSSEC and DoT, \cite{rishith2024overcoming} proposes a DNSSEC fallback mechanism in which recursive resolvers selectively establish DoT connections with ANSs when the DNSSEC chain-of-trust breaks. \\ \indent
While the proposal outlines the feasibility of transport-layer fallback to recover authenticity in the presence of broken parent-child \texttt{DS} record links, it remains largely conceptual. In this work, we implement this TLS-based fallback mechanism and validate its effectiveness and performance. Furthermore, we extend this idea of a fallback mechanism by proposing a QUIC-based fallback mechanism that uses QUIC's reduced handshake latency. 

\section{Proposed Work: DNSSEC Fallback to QUIC}
\label{sec:Proposed_Work}
This section presents a QUIC-based transport-layer fallback that replaces the TCP+TLS handshakes used in the DoT-based design in~\cite{rishith2024overcoming}. The high-level mechanism for both cases is that the resolver negotiates a secure channel with the nameserver on detecting a missing or mismatched \texttt{DS} record. By using DoQ, the proposed approach reduces resolver-to-authoritative nameserver latency by reducing handshake RTTs, particularly when the fallback mechanism is triggered without pre-existing transport state and under workloads involving multiple concurrent DNS queries.

A DoQ fallback mechanism inherits the security model of QUIC/TLS: confidentiality, integrity, and server authentication based on the Public Key Infrastructure (PKI). Like DoT, DoQ substitutes the missing or mismatched \texttt{DS} by authenticating the ANS via an IP-bound certificate in its handshake. This design shifts trust to the correctness of the ANS certificate issuance and the resolver's policy for accepting IP-bound certificates.

\begin{figure}[t]
    \centering
    \includegraphics[width=0.8\linewidth]{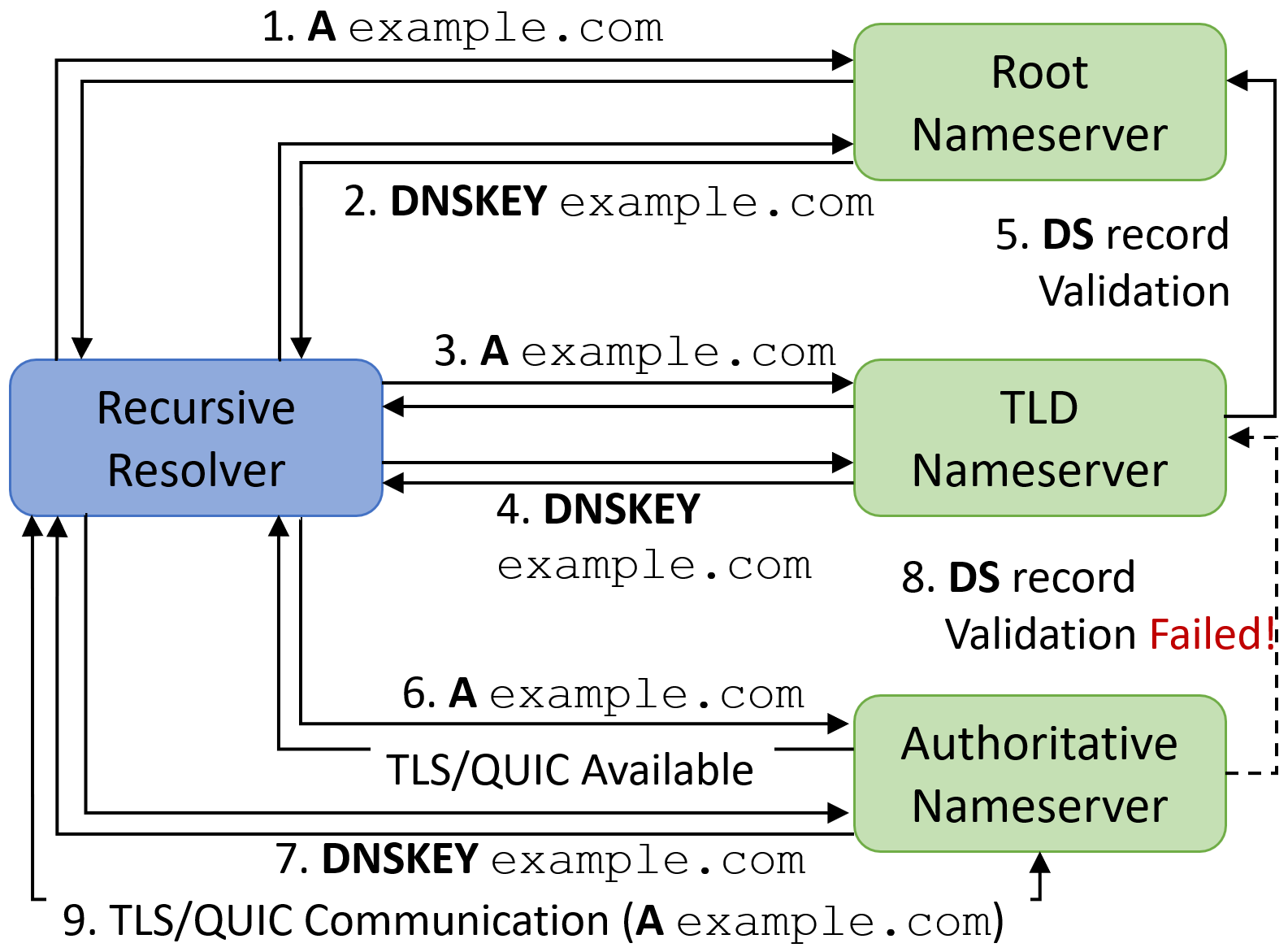}
    \caption{DNSSEC-enabled query resolution with TLS/QUIC fallback on broken chain-of-trust}
    \label{fig:dnssec-full-query-failed}
\end{figure}

\subsection{Assumptions and Primitives}
We assume that the recursive resolver and ANS both implement DoQ, and that the ANS possesses an IP-bound TLS certificate signed by a Certificate Authority (CA) acceptable to the resolver. We describe how DoQ support is communicated from the ANS to the resolver. We examine two cases of broken chain-of-trust during DNSSEC-enabled resolution.
\begin{enumerate}
    \item When DNSSEC is not implemented at the ANS, the TLD nameserver does not return a \texttt{DS} record (step 3 of Figure~\ref{fig:dnssec-full-query-failed}). In this case, similar to the TLS-fallback mechanism in ~\cite{rishith2024overcoming}, the resolver explicitly requests DoQ communication to the ANS by adding information in the additional section of its first query (via EDNS(0)). A positive response from the ANS makes the resolver aware of DoQ support.
    \item However, when DNSSEC is incorrectly implemented, i.e., the \texttt{DS} record does not match the latest version returned by the ANS, the resolver cannot detect the mismatch until it performs the child \texttt{DNSKEY} validation using the \texttt{DS} record. As a result, the recursive resolver would query the ANS for the required resource record and a \texttt{DNSKEY} record, assuming a valid, unbroken trust chain. We cover this gap in~\cite{rishith2024overcoming} by supplementing it with a signaling mechanism. Internet drafts such as~\cite{draft-transport-signaling} propose opportunistic signaling mechanisms on an ANS response to the recursive resolver. Following the same, we propose that signaling of DoT or DoQ support be used by the ANS when the initial response is sent back (step 6 of Figure~\ref{fig:dnssec-full-query-failed}).
\end{enumerate}

Nevertheless, in both these cases, the recursive resolver becomes aware of the support of DoQ at the ANS only after its first query has been answered.

\begin{figure*}[!t]
    \centering
    \begin{subfigure}[t]{\columnwidth}
        \centering
        \includegraphics[width=0.98\linewidth]{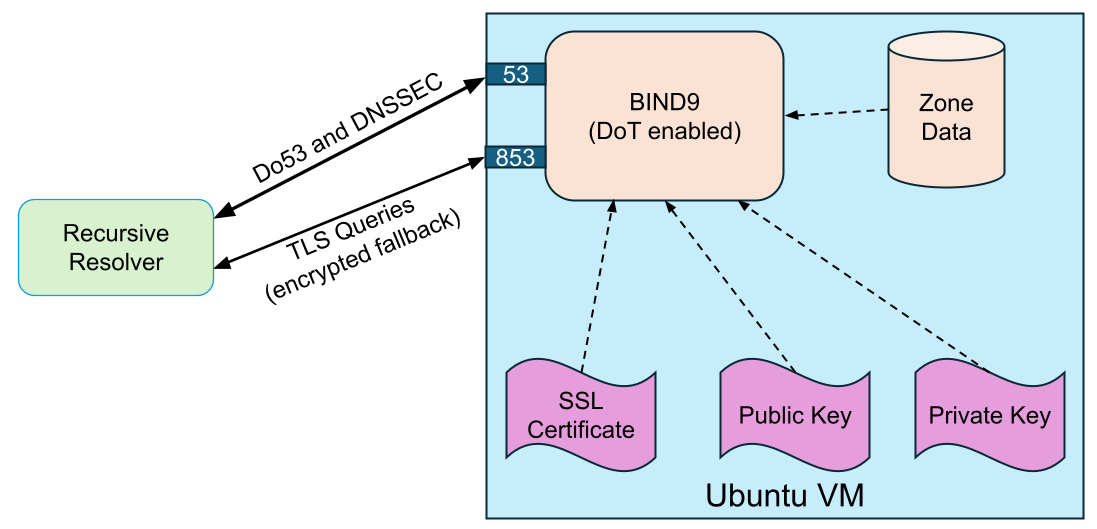}
        \caption{DoT-enabled Authoritative Nameserver with BIND9}
        \label{fig:bind-dot}
    \end{subfigure}
    \hfill
    \begin{subfigure}[t]{\columnwidth}
        \centering
        \includegraphics[width=0.98\linewidth]{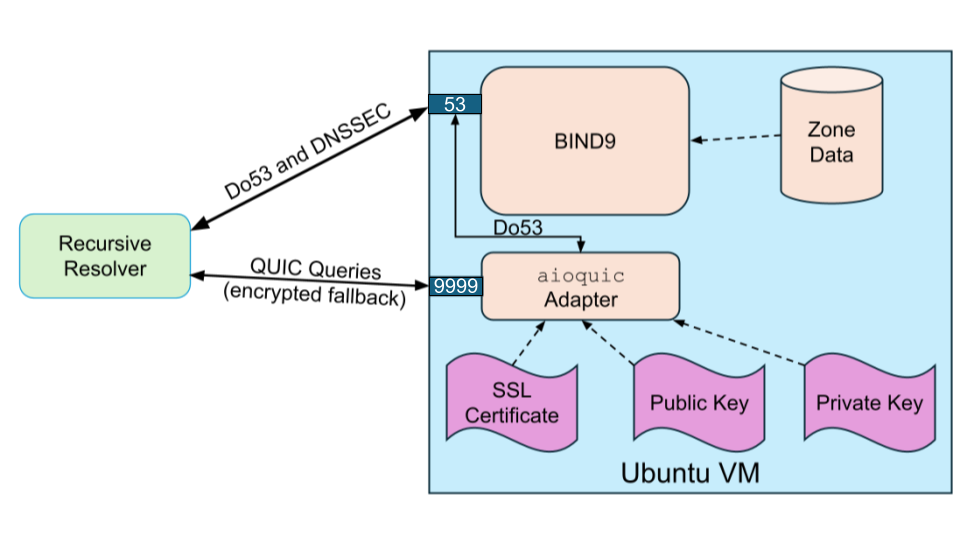}
        \caption{DoQ-enabled Authoritative Nameserver using BIND9 and \texttt{aioquic}}
        \label{fig:bind-doq}
    \end{subfigure}
    \caption{Authoritative Nameserver deployment with encrypted DNS transports.}
    \label{fig:bind-dot-doq}
\end{figure*}

\subsection{DoQ fallback and message flow}
The DoQ-fallback flow follows and extends the steps in the DoT design in~\cite{rishith2024overcoming}. Below, we enumerate the steps required for a QUIC-fallback.

\begin{enumerate}
    \item The resolver issues queries with the \texttt{DO} bit set, and receives delegation and glue information from the root and TLD nameservers as usual.
    \item The two cases of islands of security are described below:
    \begin{enumerate}
        \item DNSSEC is not implemented at the ANS.
        \begin{itemize}
            \item The resolver detects a broken chain (missing \texttt{DS}) for the child zone (after step 3 in Figure~\ref{fig:dnssec-full-query-failed}).
            \item The resolver marks the delegation as \texttt{DS}-missing and then issues a follow-up query to the supposed ANS.
            \item If the ANS supports DoQ, it signals support in the additional section or via an EDNS(0) option (in step 6 of Figure~\ref{fig:dnssec-full-query-failed}) along with the unsigned \texttt{RRSet}. If it does not support DoQ, no bit is set (or no additional section is added).
        \end{itemize}
        \item DNSSEC is implemented at the ANS, but there is a (yet undetected) invalid \texttt{DS} record.
        \begin{itemize}
            \item The resolver sends a regular DNSSEC-enabled query to the ANS for the \texttt{A} record.
            \item As described above, the ANS signals its support for DoQ using an EDNS(0) option or an additional section. At this point, the resolver does not yet act on the additional information as the broken trust chain has not been detected.
            \item The resolver sends another query for the \texttt{DNSKEY} records. The validation of the returned \texttt{DNSKEY} would fail at this stage (as shown in step 8 of Figure~\ref{fig:dnssec-full-query-failed})
        \end{itemize}
    \end{enumerate}
    \item Since the resolver is now aware of both the broken chain-of-trust and the QUIC support at the ANS, it initiates a QUIC connection (as shown in step 9 of Figure~\ref{fig:dnssec-full-query-failed}).
    \item If the certificate returned by the ANS during the QUIC handshake does not reference the IP of the ANS reported by the TLD nameserver, the resolver aborts the connection.

    \item If the IP matches, the resolver tries to verify the server certificate binding. Verification succeeds only if the certificate chain validates to a trusted root CA or to a resolver-configured CA.
    \item After the handshake completion, the DNS transaction occurs over the QUIC stream. The resolver uses the authenticated channel and IP-bound certificate to accept the returned answer as an alternative authentication signal. Optionally, the resolver caches the QUIC session ticket (for 0-RTT resumption) and may reuse the established connection for subsequent queries to the same ANS, reducing handshake overhead.

\end{enumerate}

\section{Experimental Evaluation}
\label{sec:Experimental_Evaluation_DNSSEC}
To evaluate the feasibility and performance of our DNSSEC fallback design, we implement the TLS and QUIC-based mechanisms.

The objective is to measure the additional latency and network overhead introduced when the recursive resolver establishes authenticated channels with the ANS after a DNSSEC validation failure.

\subsection{Experimental Setup}
Our experiments focus exclusively on the resolver-to-ANS interaction, since this is where the DNSSEC chain-of-trust often breaks.

We purchased the domain \texttt{dns-checker-test.shop} and deployed its ANS on an Ubuntu~22.04 virtual machine hosted on Google Cloud Platform (GCP). BIND9\footnote{BIND9: \url{https://www.isc.org/bind/}\label{BIND}} was used at the ANS to manage DNSSEC signing and zone data. ECDSA keys were generated using curve P-256 and SHA-256, following RFC~6605~\cite{rfc6605}. \texttt{DS} record propagation to the parent \texttt{.shop} TLD was handled through the registrar (GoDaddy).

Because BIND9\footref{BIND} does not natively support QUIC, we ran a Python-based DoQ adapter (based on a DoQ server built with \texttt{aioquic}\footnote{\url{https://github.com/aiortc/aioquic/blob/main/examples/}}) alongside BIND9. The adapter accepts DNS queries over QUIC, forwards them to BIND9 for resolution, and returns the encrypted responses over the same QUIC connection to the resolver.

On the resolver end, we used a custom script built using \texttt{dnspython}, \texttt{dnslib}, and \texttt{aioquic}. The resolver script performs DNSSEC validation, detects \texttt{DS} mismatches, and triggers either TLS/QUIC-based authenticated fallback.

To emulate a break in the DNSSEC chain, we modify the ANS keys to create a mismatch between the \texttt{DNSKEY} and \texttt{DS} records. Thus, the resulting key no longer hashes to the \texttt{DS} record at the parent TLD, causing the resolver to reject the signature and switch to the fallback mechanisms. Figures~\ref{fig:bind-dot} and~\ref{fig:bind-doq} show the DoT and DoQ deployments used in our tests.

\subsection{Experimental Results}
We measure network load and resolution time for 100 independent queries starting across ten root ANSs labeled \{a, b, c, d, e, g, h, i, k, m\}. The four evaluated configurations are: Plain DNS (Do53), DNSSEC, DNSSEC with TLS fallback (DNSSEC-DoT), and DNSSEC with QUIC fallback (DNSSEC-DoQ).

\begin{table}[th]
    \centering
    \caption{Average network load and time per resolution (100 runs per nameserver).}
    \label{tab:combined-updated}
    \resizebox{0.98\columnwidth}{!}{
        \begin{tabular}{lrr}
            \toprule
            \multirow{1}{*}{\textbf{Protocol}} & \makecell{\textbf{Average Network Load} \\ \textbf{(b/s)}} & \makecell{\textbf{Average Resolution Time} \\ \textbf{per Query (s)}} \\ \midrule
            Do53 & 13412.5 & 0.5202 \\
            DNSSEC & 35159.7 & 0.9847 \\
            DNSSEC-DoT & 39133.1 & 2.0591 \\
            DNSSEC-DoQ & 55822.2 & 1.5040 \\
            \bottomrule
        \end{tabular}
    }
\end{table}

\begin{figure*}[!t]
    \centering
    \begin{subfigure}[t]{\columnwidth}
        \centering
        \includegraphics[width=0.92\linewidth]{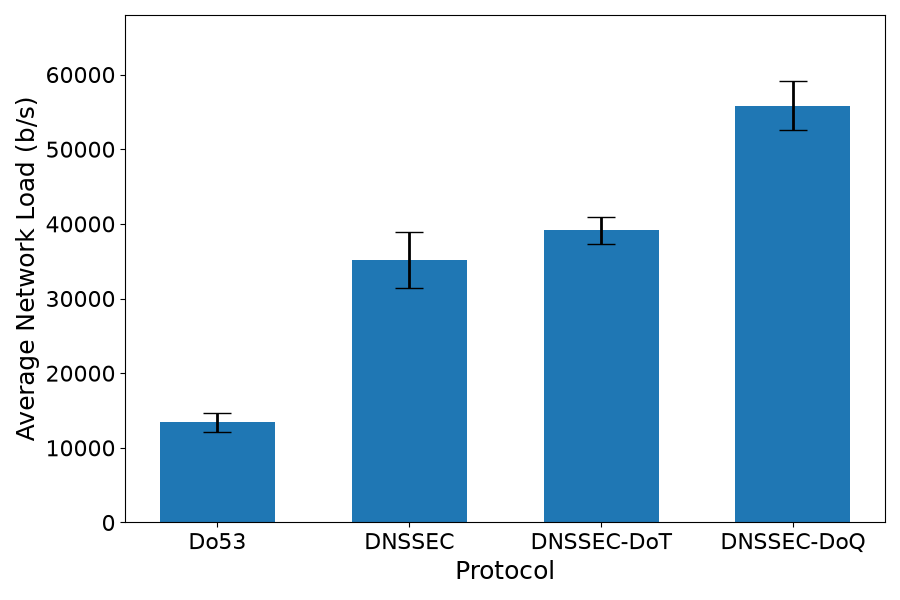}
        \label{fig:DNSSEC_Avg_network_load}
    \end{subfigure}
    \begin{subfigure}[t]{\columnwidth}
        \centering
        \includegraphics[width=0.92\linewidth]{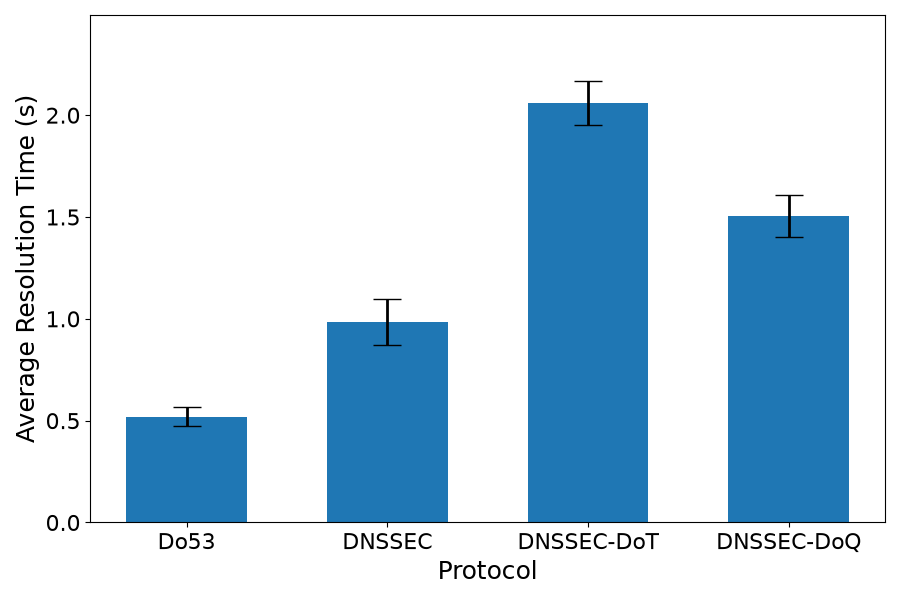}
        \label{fig:DNSSEC_Avg_resolution_time}
    \end{subfigure}
    \caption{Comparison of average network load (left), and resolution times (right) across a set of 10 root nameservers, for Do53, DNSSEC, DNSSEC-DoT, and DNSSEC-DoQ. Error bars indicate 95\% confidence intervals for 100 runs per nameserver.}
    \label{fig:DNSSEC_Comparison}
\end{figure*}

Table~\ref{tab:combined-updated} reports the aggregated averages across all root nameservers. Figure~\ref{fig:DNSSEC_Comparison} summarizes the performance impact of authenticated fallback under a DNSSEC break. Each bar represents the mean over ten root nameservers and the error bars represent the 95\% confidence interval across the ten per-nameserver means (100 runs each).

In terms of latency, DNSSEC nearly doubles the resolution time compared to plain DNS, i.e., Do53 (0.5202\,s $\rightarrow$ 0.9847\,s) -- as the \texttt{DNSKEY} lookups double the queries per resolution. The TLS fallback (DNSSEC-DoT) increases resolution time to 2.0591\,s due to the TCP/TLS handshakes, whereas the QUIC fallback (DNSSEC-DoQ) brings it down to 1.5040\,s, reducing it by $\sim$27\% relative to TLS.

Network load follows the same pattern. DNSSEC increases the average bandwidth consumption by a factor of 2.6 relative to Do53. DNSSEC-DoT introduces moderate additional overhead, while DNSSEC-DoQ increases the network load by $\sim$1.61 compared to DNSSEC, due to larger encrypted QUIC frames.

Overall, QUIC provides the best latency-overhead trade-off. Although it transfers more bytes per second than TLS, it completes the handshake faster, offering a more efficient authenticated recovery path when DNSSEC validation fails.

\subsection{Discussion}
\label{Discussion}
In this section, we discuss our threat model and assumptions of trust, the notion of decentralization, advantages and disadvantages, and also the feasibility of implementation related to our approach.

\textbf{Threat Model and Trust Assumptions:} In our threat model, we consider an attacker who can observe, spoof and modify traffic, but cannot compromise nameservers or their secrets. In such a model, it is trivial for an active attacker to inject malicious responses while using plain DNS. In practice, when the DNSSEC chain-of-trust breaks, a validating resolver either accepts the child's answers without authentication (if the \texttt{DS} record is missing), leaving them vulnerable, or rejects them (if the \texttt{DS} record does not match), leaving the zone unreachable. A DoT/DoQ fallback avoids both outcomes and provides a comparatively higher level of security.

In DNSSEC, the IP address of the ANS reported by the parent is not signed. This does not weaken DNSSEC, since the resolver authenticates the data rather than the server: the \texttt{DS} record, signed by the parent, vouches for the child zone's keys, which in turn verify the child's answers. An attacker's server without the keys cannot produce answers that can pass validation. In an IP-bound certificate-based fallback, data origin authentication is replaced by endpoint authentication: the nameserver reachable at the IP address reported by the parent is assumed to be the authentic zone authority. The certificate binds the ANS endpoint to this IP address, but its authority over the requested zone cannot be cryptographically validated unless the certificate also names the zone. The implications of this reduced assurance and mitigations are discussed below.

\textbf{Attack Scenarios and Mitigations:} An answer over a DoT/DoQ fallback will be considered valid if an attacker (i) is reachable at the IP address reported by the parent, and (ii) holds a certificate for that IP address trusted by the resolver, along with its private key. These requirements can be satisfied if the parent nameserver or the ANS is compromised, or the ANS's private keys are stolen. These scenarios are out of the scope of our threat model. However, two scenarios that fall within our threat model are described next.

First, the IP address reported by the parent may be stale: if the ANS has moved and its former IP address has been reassigned, an attacker who acquires that IP address before the delegation is updated can obtain a valid certificate for it from a trusted CA to pass the fallback check. Second, an attacker who spoofs the delegation can direct the resolver to an IP address they control and likewise obtain a certificate. Moreover, an IP-bound certificate does not indicate which zones the server is authorized to serve, so it cannot distinguish between zones co-hosted on the same IP address, and, like all PKI-based authentication, remains exposed to certificate mis-issuance.

Some of these limitations can be addressed by additionally requiring the certificate to name the zones for which it is valid in its Subject Alternative Name (SAN) field, where a CA issues a certificate only after confirming the applicant's control of both the IP address and each listed domain. With a CA-verified domain binding, an attacker who spoofs the delegation is unable to impersonate the child nameserver, as they cannot obtain a matching certificate. Additionally, co-hosted zones become distinguishable even if they share the same IP address. A stale delegation, however, remains a risk when the zone is unsigned: the holder of the stale IP address then effectively controls the zone's DNS for all clients, including the CA, and could pass the CA's validation challenge, since domain validation itself relies on resolving the zone. This is a general consequence of dangling delegations rather than of the fallback itself. Furthermore, certificate mis-issuance remains a residual risk. We use self-signed certificates in our prototype.

\textbf{Decentralization:} Early proposals to solve partial DNSSEC chains introduced a public bulletin board, where zones could publish their \texttt{DNSKEY} records, allowing resolvers to obtain keys when parent zones were unsigned or missing \texttt{DS} records~\cite{Kim2006ResolvingIO}. While this improved key availability, it did not ensure authenticity, leaving resolvers to assess trust and exposing the system to malicious entries.

This concept evolved into DNSSEC Lookaside Validation (DLV), defined in RFC 5074~\cite{rfc5074}, which used a centralized registry (e.g., \texttt{dlv.isc.org}) to store \texttt{DS} records for zones, enabling validation despite a broken chain-of-trust.

\textbf{Advantages:} Unlike the centralized approaches, our method is fully distributed, with ANSs directly providing TLS-based authentication. Our approach also reuses existing, widely deployed TLS/DNSSEC mechanisms, provides cryptographic integrity in partially deployed DNSSEC environments, and enables gradual adoption without requiring registrar cooperation.

\textbf{Overhead:} The TLS/QUIC-based fallback introduces additional latency and network overhead because it requires establishing an authenticated transport connection. However, as shown in Section~\ref{sec:Experimental_Evaluation_DNSSEC}, this overhead is acceptable for security-sensitive deployments, and a QUIC-based fallback reduces resolution time by  $\sim$27\% compared to TLS while still restoring end-to-end authenticity. Additionally, our method performs the authenticated handshake only at the point where the chain-of-trust is broken, not at every hop, resulting in lower latency than full DoT or DoQ deployments.

\textbf{Implementation:} The proposal requires updates to resolver and nameserver software to support IP-bound TLS certificate handling and signaling on a broken trust chain. Our prototype implementation with BIND9 and a custom resolver demonstrates that such integration is feasible. Future work includes evaluating the approach at scale with production resolvers and studying operational aspects, such as certificate management and key rollover policies.

\section{Conclusion and Future Scope}
\label{sec:conclusion}
In conclusion, our work extends the DNSSEC failure fallback mechanisms by using QUIC to reduce handshake latency for resolver-to-ANS authentication when DNSSEC delegation is missing or mismatched. It preserves DNSSEC validation where possible and, when the chain is broken, substitutes an IP‑bound TLS certificate presented over a QUIC handshake as an alternative trust signal. The intended practical benefit being reduced connection setup time compared to TCP/TLS. This is seen in the $\sim$27\% decrease in full resolution times compared to the DoT fallback.

\textbf{Limitations}: The DoQ fallback shares DoT's fundamental limitation: it replaces parent-sponsored DNSSEC authentication with PKI-based authentication of the ANS endpoint. It therefore complements validation when DNSSEC checks fail, but is not a substitute for the parent-sponsored trust. Further, its adoption requires changes to the resolver and nameservers, and the availability of IP-bound certificates from trusted issuers.

\textbf{Future Scope}: Although we have described and evaluated a QUIC-based DNSSEC fallback mechanism here, its security implications at scale warrant further analysis, including threat models for certificate-issuance abuse and mitigations (e.g., constrained PKI, certificate transparency, or resolver policy restrictions). Studying ecosystem incentives and deployment pathways -- registrar/registry practices, CA willingness to issue IP‑bound certificates, operational costs, and potential standards updates -- will further clarify the barriers to broader adoption of QUIC‑based authoritative transport.

\section*{Acknowledgement}
This work was supported by the Anusandhan National Research Foundation, Department of Science and Technology, Government of India, under Grant CRG/2023/008669.

\balance
\bibliographystyle{IEEEtran}
\bibliography{references}

\end{document}